\documentclass[conference]{IEEEtran}
\IEEEoverridecommandlockouts

\usepackage{cite}
\usepackage{amsmath,amssymb,amsfonts}
\usepackage{algorithmic}
\usepackage{graphicx}
\usepackage{balance}
\usepackage{booktabs}
\usepackage{tabularx}
\usepackage{array}

\usepackage{textcomp}
\usepackage{xcolor}
\usepackage{url}

\def\BibTeX{{\rm B\kern-.05em{\sc i\kern-.025em b}\kern-.08em
    T\kern-.1667em\lower.7ex\hbox{E}\kern-.125emX}}
\begin{document}

\title{A Low-Cost EOG Analog Front End for Saccadic-Velocity Monitoring of Nocturnal Hypoglycemia}

\author{
\IEEEauthorblockN{Pahan Jayarathna\textsuperscript{1}, Akila Wijesinghe\textsuperscript{2}, Madushan Wickramasinghe\textsuperscript{3}, Dharmakeerthi Nawarathna\textsuperscript{2,3}}
\IEEEauthorblockA{\textsuperscript{1}\textit{Princess Anne High School, Virginia Beach, VA 23462} \\
\textsuperscript{2}\textit{Biomedical Engineering Program},\textsuperscript{ 3}{Department of Electrical \& Computer Engineering}, \\
\textit{Old Dominion University}, Norfolk, VA 23508, USA}
}

\maketitle
\begin{abstract}
Nocturnal hypoglycemia (blood glucose below 70 mg/dL during sleep) often goes unnoticed, and existing detection methods such as continuous glucose monitors (CGMs) and finger-prick testing are invasive and costly. Hypoglycemia slows saccadic eye movements, offering a non-invasive alternative. Here we present a design and bench validation of a low-cost electrooculography (EOG) analog front end (AFE) for a wearable saccadic-velocity monitor. AFE was built using an INA118 instrumentation amplifier, reference buffer circuit, and a protection diode to convert a bipolar, millivolt-level signal into the 0–3.3 V output. Testing was done using a 10 mV, 1 kHz simulated input, and the output was centered near the 1.56 V reference and stayed inside the ADC window.
\end{abstract}


\section{Introduction} 
The global prevalence of diabetes among adults roughly doubled from about 7\% in 1990 to approximately 14\% in 2022, with an estimated 830 million people affected \cite{sindato2025narrative}, and it is projected to be 1.3 billion people by 2030 \cite{halsey2023global}. Nocturnal hypoglycemia \cite{Harnish_2024,kulzer2024nocturnal} is a life-threatening condition in which blood glucose falls below 70 mg/dL at night. Severe episodes can cause seizures or loss of consciousness, often without the patient noticing or warning signs \cite{kulzer2024nocturnal}. Therefore, there is an urgent need for hypoglycemic awareness\cite{fanelli2020hypoglycemia}.

Currently, CGMs and finger-prick devices are used for monitoring blood glucose levels. CGMs provide real-time glucose measurements that can be automated for insulin delivery (AID) systems  \cite{yoo2023advances}, and finger-prick devices provide one-time measurements. Unfortunately, these methods are invasive and require vascular penetration or subcutaneous insertion. Additionally, the CGM sensors are expensive, and patients must replace them every 2–3 weeks \cite{bernabe2023use}.

In contrast, non-invasive alternatives utilize galvanic skin response (GSR), electrocardiography (ECG), or tremor \cite{obiuwevwi2026towards}. These methods rely on autonomic responses and therefore have moderate accuracy. For example, 76\% sensitivity and specificity were reported for integrated ECG and accelerometry \cite{obiuwevwi2026towards}. 

To address this critical issue, in this work, we have developed a method using patients’ eye tracking. Our rationale for eye tracking is that hypoglycemia is also closely related to the central nervous system. Moreover, saccades are generated by cortical circuitry, so their peak velocity is sensitive to central nervous system perturbations. Recently, Thompson et al.\cite{thompson2012fatigue} reported that fatigue and induced hypoglycemia impaired saccade velocity. An eye-tracking methodology was later proposed specifically for nocturnal hypoglycemia detection \cite{jayarathna2025nocturnal}.

Electrooculography (EOG) can be utilized to measure these fast, ballistic saccades using the skin electrodes near the eyes. Additionally, in real-world applications, these electrodes can be fitted in a sleep mask or headband. This will make saccadic velocity a viable candidate for a wearable and sleep-compatible early warning system.

An EOG-based saccadic-velocity monitor requires an analogue circuit or AFE to amplify the weak bipolar EOG signal and convert it into a unipolar signal. This signal is fed into a digital converter or ADC and digitized. A poorly designed AFE can clip and produce noise in the EOG signal. Additionally, to minimize the damage to the ADC, the AFE must modulate the EOG to fall within the allowable limits of the ADC  \cite{montgomery2023introducing}. This study focuses on AFE circuit design that addresses key issues outlined earlier. More specifically, we have first designed an AFE circuit with a variable gain from 0 to 3.3. Second, we validated the AFE gain for real-world EOG signals, and finally, we developed next steps toward a deployable nocturnal monitor.

\section{Related Work}

It has been demonstrated that the physiological tremor can be used to identify the early autonomic response to falling glucose levels  \cite{zahed2018noninvasive,zhu2018non}. Dave et al. \cite{dave2024detection} combined ECG-derived heart-rate-variability features with accelerometer data and reported 76\% sensitivity and specificity using a regression model. Galvanic Skin Response (GSR) has been investigated as a low-cost, single-sensor indicator of glycemic state  \cite{obiuwevwi2025toward} and extended into a multimodal GSR and heart-rate fusion framework \cite{obiuwevwi2026towards} on the OhioT1DM dataset, improving sensitivity over single modalities. 

Kanwade et al. \cite{kanwade2017study}surveyed EOG signal generation, acquisition, and analysis methods, and highlighted the need for low-noise, high-CMRR amplification for an EOG signal. Dry-electrode EOG glasses matched a gel-based gold standard for saccade and blink detection \cite{barbara2018comparative}; a soft wireless headband with stretchable dry electrodes showed that comfortable, long-duration EOG recording is achievable outside the laboratory \cite{ban2023soft}. 

\section{System Design and Methodology}

\subsection{System Architecture}
\begin{figure}[t]
\centering
\includegraphics[width=\columnwidth]{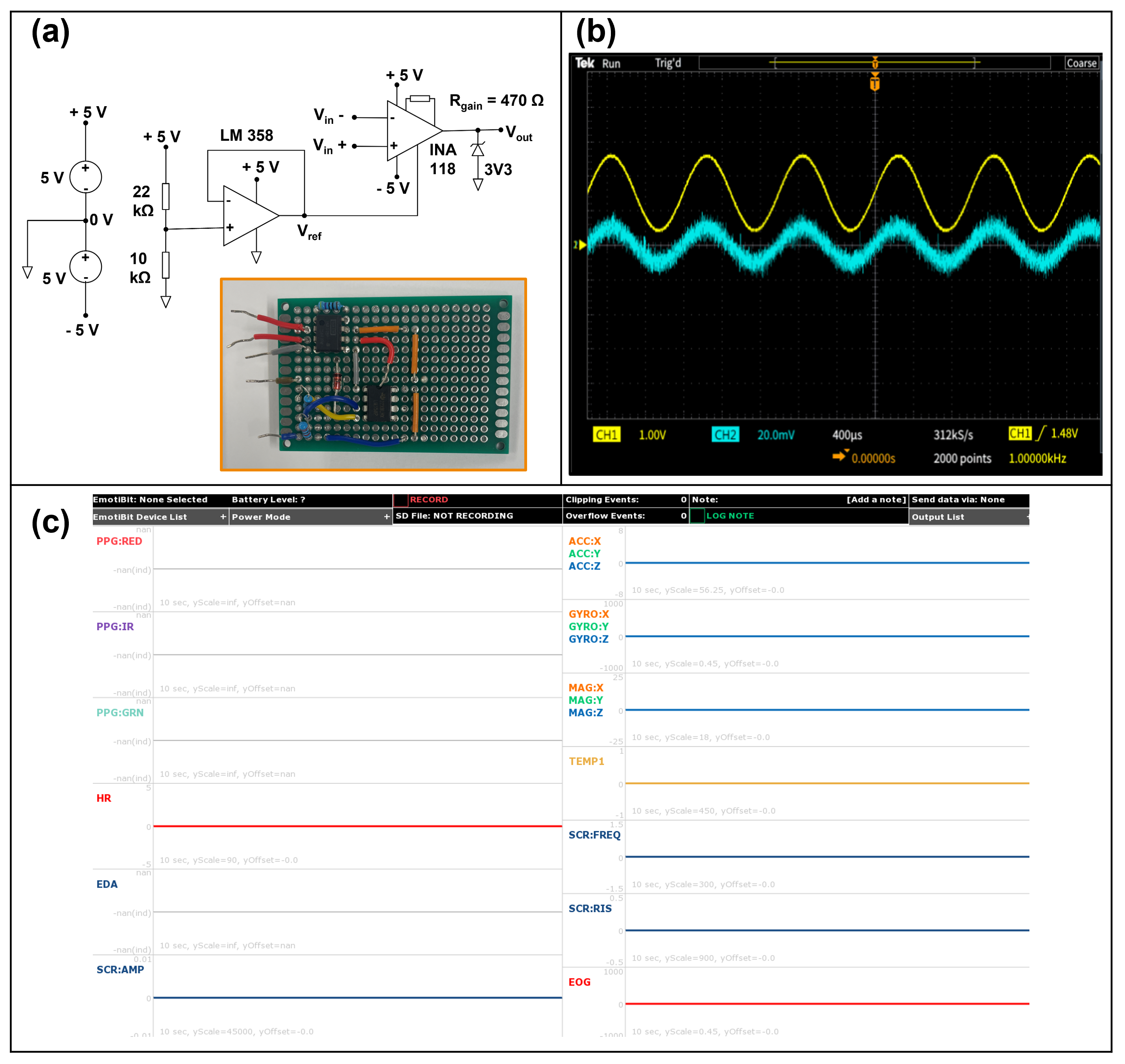}
\caption{(a) AFE schematic (inset: veroboard prototype). (b) Simulated input (blue, 20\,mV/div) and output (yellow, 1\,V/div). (c) EmotiBit display with EOG channel.}
\label{fig:afe}
\end{figure}

Fig.~\ref{fig:afe}(a) shows the schematic of the proposed AFE. Two 5\,V rails (V1, V2) form a split supply. A resistive divider ($R_1 = 22$\,k$\Omega$, $R_2 = 10$\,k$\Omega$) taps a fixed fraction of the 5\,V rail to set a reference voltage, which is buffered by an operational amplifier (LM358P, Texas Instruments, Dallas, TX, USA) designed as a unity-gain follower. The output was applied to the reference (REF) pin of a precision instrumentation amplifier (INA118, Texas Instruments, Dallas, TX, USA). The INA118 sensor inputs accept the bipolar EOG signal, $R_G$ sets the gain, and the level-shifted output passes through protection diode D1 as $V_{\mathrm{out}}$ to an analog input for digitization (EmotiBit, Connected Future Labs, LLC, Reno, Nevada, USA), display, and storage.

The design separates gain from level shifting: the INA118 only amplifies, while the divider-and-buffer branch sets a stable DC offset, so the reference can be re-centered for a different ADC without altering $R_G$, and vice versa. This also lets the reference branch be verified in isolation before gain is characterized.

\subsection{Instrumentation Amplifier Stage}
The INA118 was utilized for this study because of its large common-mode rejection ratio (CMRR) and input impedance. Additionally,  having a single gain resistor and a dedicated REF pin avoided the need for a matched-resistor network and a summing stage or a discrete difference amplifier. The amplifier gain ($A_v$) follows the standard relation::
\begin{equation}
A_v = 1 + \frac{50\,\mathrm{k\Omega}}{R_G} = 1 + \frac{50\,\mathrm{k\Omega}}{470\,\Omega} \approx 107.4
\label{eq:gain}
\end{equation}

$A_v$ of 107 was expected for bench testing. We have used 10mV sinusoid as the raw EOG signal.  The expected output amplitude was 
$A_v V_{\mathrm{in}} \approx 107.4 \times 10\,\mathrm{mV} \approx 1.07$\,V, which places the output within the EmotiBit ADC input range once the DC reference offset was applied.

Raw EOG is bipolar, but the EmotiBit ADC accepts only a unipolar 0–3.3V input. The resistive voltage divider was used to generate a fixed DC reference ($V_{\mathrm{ref}}$). $V_{\mathrm{ref}}$ was calculated using:
\begin{equation}
V_{\mathrm{ref}} = 5\,\mathrm{V} \cdot \frac{R_2}{R_1 + R_2} = 5 \cdot \frac{10}{32} \approx 1.56\,\mathrm{V}
\label{eq:vref}
\end{equation}

$V_{\mathrm{ref}}$ was applied to the INA118 REF pin so that the amplifier output swings around 1.56V rather than 0V. The LM358P was chosen for availability and adequate DC bandwidth since it was in the reference path rather than the signal path. Additionally, it presents a low output impedance to the REF pin and prevents the reference node from being loaded by the instrumentation amplifier’s internal reference circuitry, which would otherwise introduce gain and offset error.

Combining the gain and reference stages, the expected output for a 10\,mV-amplitude input is
\begin{equation}
V_{\mathrm{out}} = V_{\mathrm{ref}} \pm A_v V_{\mathrm{in}} \approx 1.56 \pm 1.07\,\mathrm{V}
\label{eq:vout}
\end{equation}
which is inside the ADC's 0--3.3\,V window with roughly 0.67\,V of headroom below the upper rail. Because real EOG electrodes can produce transient artifacts, such as blinks or electrode motion, that are substantially larger than a clean saccadic waveform, a shunt diode (D1) at the amplifier output limits overvoltage from such transients to protect the EmotiBit ADC under fault or artifact conditions.

\subsection{Prototype Fabrication and Interference Rejection}
After breadboard verification, the circuit was hand-soldered on veroboard (Fig.~\ref{fig:afe}(a), inset) to reduce contact and connector noise. Because raw EOG is small, 50/60\,Hz powerline coupling and motion-induced electrode--skin impedance changes can dominate the signal; the INA118's three-op-amp topology provides the high CMRR and input impedance standard for biopotential front ends, consistent with prior EOG and EMG work~\cite{kanwade2017study}. Additionally, the present prototype does not yet include a notch or band-pass filter, so line-frequency rejection currently relies solely on the INA118's intrinsic CMRR.

A commercial function generator (AFG-1062, Tektronix, Beaverton, OR, USA)  synthesized a 10mV-amplitude (1kHz sinusoid) as the simulated raw EOG input. An oscilloscope (TBS 1202C, Tektronix, Beaverton, OR, USA)   channel 2 was programmed to monitor the raw input at 20mV/div, and channel 1was programmed to monitor the conditioned output at 1V/div. The AFE output was routed to an EmotiBit analog channel.

\section{Results}
Fig.~\ref{fig:afe}(b)shows the oscilloscope capture of the bench test. The conditioned output (yellow) preserves the 1kHz input frequency (blue) without visible distortion at this test frequency. Additionally, the output has clear visible increase in amplitude relative to the input, and as expected it is centered near 1.6V.  The high-frequency noise on the blue trace is attributable to the oscilloscope’s floor at  20\,mV/div.

The observed output centering of approximately 1.6V closely matches the computed reference of 1.5625V which  indicateing that the LM358P buffer was not measurably loaded. The output amplitude on the 1V/div scale shows amplification on the order of the predicted ${\sim}1.07$\,V at $A_v \approx 107$, and the full expected excursion of approximately 0.49--2.63\,V remains inside the EmotiBit's 0--3.3\,V window. A quantitative gain measurement is the immediate next step.

In Fig.~\ref{fig:afe}(c), the EmotiBit EOG channel is populated and updating alongside its PPG, inertial, temperature, and EDA/GSR channels, confirming that the conditioned output was received and displayed without additional level shifting. Because the 1\,kHz test tone exceeds the intended EOG band, digitization fidelity must still be verified with in-band signals.

\section{Discussion and Conclusion}

If saccadic velocity from this AFE can be linked to glycemic state with clinically useful sensitivity, its appeal is its passivity and low cost: EOG needs no subcutaneous insertion or consumable sensors and can fit in a sleep mask or headband. Fused with GSR or heart-rate features, it could improve on any single modality.

Real EOG lies mostly below ${\sim}100$\,Hz at roughly 15--20\,$\mu$V per degree of eye rotation, so a $10^{\circ}$ saccade (${\sim}200$\,$\mu$V) yields only ${\sim}21$\,mV at the output at the present gain. We will therefore characterize gain and noise over 0.5--100\,Hz with an attenuated input and increase the overall gain in a later stage. Electrode offset at this DC-coupled gain may require a lower first-stage gain followed by high-pass filtering, which would also suppress DC drift and low-frequency motion artifacts, as in other EOG front ends~\cite{kanwade2017study}.

We have used a single synthesized sinusoid (10mV, 1kHz) in the validation study rather than skin electrodes, so electrode–skin impedance drift, facial EMG crosstalk, and motion artifact are uncharacterized, as is behavior across real saccade and blink amplitudes and frequencies. The design has no band-pass or notch filtering. It is bench-powered and will move to an isolated battery supply with leakage-current checks before contacting skin. Finally, a key open question is how saccadic velocity can be measured overnight: with eyes closed, rapid eye movements occur mainly in rapid eye movement (REM) sleep and are not visually guided, and whether their velocity reflects glycemic state is untested.

\section*{Acknowledgment}
The authors acknowledge that AI tools were utilized to edit and fine-tune the language of this work. No AI tools were used for experimental design or technical write-up development.

\bibliographystyle{IEEEtran}
\balance
\bibliography{ref}

\end{document}